\documentclass[%
 reprint,
 amsmath,amssymb,
 aps,
]{revtex4-2}

\usepackage{graphicx}
\usepackage{dcolumn}
\usepackage{bm}
\usepackage{amsmath}  
\usepackage{physics}  
\usepackage{slashed}  
\usepackage{amssymb}
\usepackage{wrapfig}
\usepackage{float}
\usepackage{mathtools}

\usepackage{multirow}

\usepackage[compat=1.1.0]{tikz-feynman}

\usetikzlibrary{decorations.pathmorphing}
\tikzset{photonline/.style={decorate, decoration={snake, amplitude=1.5pt, segment length=4pt, post length=2pt}}}

\usetikzlibrary{decorations.pathmorphing, decorations.markings, arrows.meta}
\tikzset{
  photonline/.style={decorate, decoration={snake, amplitude=1.2mm, segment length=3mm}},
  fermionarrow/.style={postaction={decorate}, decoration={markings, mark=at position 0.5 with {\arrow{Stealth}}}}
}

\usepackage{hyperref}

\usepackage{xcolor}

\newcommand{\g}{\gamma}
\newcommand{\m}{\mu}
\newcommand{\n}{\nu}
\newcommand{\del}{\delta}

\newcommand{\s}{\sigma}

\newcommand{\G}{\Gamma}

\newcommand{\br}{\text{BR}}

\newcommand{\epem}{e^+ e^-}
\newcommand{\mpmm}{\mu^+ \mu^-}
\newcommand{\pppm}{\pi^+ \pi^-}
\newcommand{\lplm}{l^+ l^-}
\newcommand{\kmin}{k_{\text{min}}}
\newcommand{\kmax}{k_{\text{max}}}
\newcommand{\fbrem}{f_{\text{brem}}}
\newcommand{\rnuc}{r_{\text{nuc}}}
\newcommand{\Ebeam}{E_{\text{beam}}}

\begin{document}


\title{Probing $\eta/\eta'$ decays at LDMX}

\author{Shayarneel Kundu}
\email{skundu4@stanford.edu}
\affiliation{
 SLAC National Accelerator Laboratory, 2575 Sand Hill Road, Menlo Park, CA 94025, USA}
\affiliation{Department of Physics, Stanford University, Stanford, CA, 94305, USA.}

\author{Philip Schuster}%
\email{schuster@slac.stanford.edu}
\affiliation{
 SLAC National Accelerator Laboratory, 2575 Sand Hill Road, Menlo Park, CA 94025, USA}

\date{\today}

\begin{abstract}
We study how the Light Dark Matter eXperiment (LDMX) can probe rare decays of $\eta$ and $\eta'$ mesons produced by bremsstrahlung photons in the target and calorimeter. With the standard LDMX missing-momentum trigger, we project sensitivity to invisible branching fractions of order $10^{-8}$ for both mesons, an improvement of roughly three orders of magnitude over current limits. We also propose searching for a light scalar or axion-like particle produced in $\eta$ and $\eta'$ decays in the target. The forward boost of the parent mesons brings much of the final state within the detector's acceptance, allowing a search for a narrow peak in the electron or muon pair invariant mass. For light scalars, we project branching-fraction limits up to three orders of magnitude below existing bounds since these channels have negligible Standard Model backgrounds. For axion-like particle channels, ordinary $\eta/\eta'$ decays produce a smooth background, and we project an improvement of about an order of magnitude over current limits in parts of the axion mass range.
\end{abstract}

\maketitle


\section{Introduction}\label{sec:intro}

Rare decays of the $\eta$ and $\eta'$ offer a way to search for light particles with flavor-diagonal couplings to quarks, since such particles can be emitted in transitions between neutral mesons without changing quark flavor. These decays complement searches for new particles in flavor-changing kaon decays, and the larger masses of the $\eta$ and $\eta'$ also allow us to explore a wider range of new particle masses than is accessible in pion decays.

Consider a light scalar $S$, such as those arising in Higgs portal models \cite{OConnell:2006rsp} or models with preferential couplings to particular quark flavors \cite{Batell:2018fqo, Batell:2021xsi}. The decay $\eta \to \pi^0 S$ can produce a scalar with a mass as large as 410 MeV. In the isospin limit, the transition from an isosinglet $\eta$ to an isovector $\pi^0$ probes the difference between the scalar couplings to up and down quarks, and the decay $\eta' \to \eta S$ covers nearly the same mass range but probes a different combination of couplings, including the coupling to strange quarks. A complementary motivation comes from models in which a light pseudoscalar mixes with the neutral mesons, an example of which is a light CP-odd Higgs boson in the next-to-minimal supersymmetric Standard Model \cite{Domingo:2016yih}. 

These rare decays can also be sensitive to axion channels. In the pionphobic axion models \cite{Alves:2017avw, Alves:2020xhf}, the couplings to up and down quarks are arranged to suppress axion-pion mixing, without suppressing mixing with the $\eta$ and $\eta'$. Decays such as $\eta/\eta' \to \pppm a$ can therefore probe axions that are difficult to detect in searches that rely only on pion mixing. More generally, the rates for these decays depend on the axion couplings to quarks and gluons and on the interactions of the final-state pions \cite{Alves:2024dpa, Aloni:2018vki, Bauer:2020jbp, Gao:2022xqz}. Mixing with an axion-like particle can also lead to invisible meson decays. If the axion-like particle couples to light dark fermion $\chi$, the $\eta$ and $\eta'$ can decay directly to $\chi \bar \chi$ through this mixing \cite{Gninenko:2024portal}.

The Light Dark Matter eXperiment (LDMX) \cite{LDMX:2018cma, LDMX:2025bog} can produce a large sample of $\eta$ and $\eta'$ mesons in the course of its search for light dark matter \cite{Izaguirre:2014dua, Berlin:2018bsc}. As beam electrons traverse a thin target, they radiate bremsstrahlung photons that can produce mesons in the target or downstream calorimeter. If a meson carries away most of the beam energy and decays invisibly, the event can pass the standard LDMX missing-momentum selection. Mesons produced in the target also offer a second opportunity, their forward boost allows LDMX to reconstruct visible decay products and search for a light scalar or axion-like particle as a narrow peak in the dilepton invariant mass.

Previous studies have explored the sensitivity of LDMX to invisible decays of the vector mesons $\rho$, $\omega$, and $\phi$ \cite{Schuster:2021mlr} and to visible decays of short-lived axion-like particles and dark photons \cite{Gaiser:2026kkx}. We extend both approaches to rare decays of the pseudoscalar mesons $\eta$ and $\eta'$. To further motivate this study, we estimate the number of $\eta$ and $\eta'$ mesons available for an invisible decay search at LDMX. Most high-energy bremsstrahlung photons convert to $\epem$ pairs in the target or calorimeter. The probability that a photon instead produces a meson $P = \eta, \eta'$ is approximately the ratio of the photoproduction cross section to the pair-production cross section. The per-nucleon pair-production cross section is approximately $7m_N/(9X_0)$, where $m_N$ is the nucleon mass and $X_0$ is the radiation length in $\mathrm{g/cm^2}$. For tungsten and a representative photoproduction cross section $\sigma_P$ per nucleon, as in figure \ref{fig:sigma_photoproduction}, we obtain
\begin{equation}
    p_P \sim 5 \times10^{-7}
    \left( \frac{X_0}{6.76 \mathrm{g/cm^2}} \right)
    \left( \frac{\sigma_P}{0.1 \mu \mathrm b} \right).
\end{equation}
For $N_e$ electrons on target (EoT), let $\fbrem$ denote the mean number of bremsstrahlung photons per electron energetic enough to contribute to the search. If a fraction $\epsilon_{\rm eff}$ of invisible decays passes the event selection, the effective pseudoscalar yield is $N_P^{\rm eff} = N_e \fbrem p_P \epsilon_{\rm eff}$. For the illustrative values below, we obtain
\begin{equation}
    N_P^{\rm eff} \simeq 5 \times 10^7 \left( \frac{N_e}{10^{16}} \right) \left( \frac{\fbrem}{0.1} \right) \left( \frac{p_P}{5 \times 10^{-7}} \right) \left( \frac{\epsilon_{\rm eff}}{0.1} \right).
\end{equation}
Assuming that we see no signal events, we can constrain the branching ratio for rare processes to $\sim 10^{-7}$. The sensitivity therefore depends on both the rate of meson production by hard photons and the fraction of events that survive the recoil veto.

In section \ref{sec:meson_physics} we describe the invisible and visible decay searches at LDMX. In section \ref{sec:yields} we calculate the meson yields in the target and calorimeter. Sections \ref{sec:inv_constraints} and \ref{sec:vis_constraints} present the backgrounds, event selections, and projected sensitivities for invisible and visible decays, respectively. We conclude in section \ref{sec:outlook} with the detector studies needed to refine these projections. Appendices detail the calculations for photoproduction \ref{app:cross_section_calc}, recoil veto \ref{app:veto_calc}, and forward acceptance \ref{app:acceptance_calc}.

\section{New Physics at LDMX}\label{sec:meson_physics}

Electron fixed-target experiments provide a sensitive probe of light dark sectors \cite{Bjorken:2009mm, Batell:2009di, Izaguirre:2014dua, Reece:2009un}. If the particles produced in an electron-nucleus collision escape detection, their presence can be inferred from the energy and momentum carried away from the interaction. NA64 \cite{Banerjee:2019pds, NA64:2020qwq, Gninenko:2020hbd} searches for such events by measuring the energy deposited in an electromagnetic calorimeter. LDMX \cite{LDMX:2018cma, LDMX:2025bog} employs a thin target instrumented with upstream and downstream tracking detectors to measure the momenta of the incident and recoil electrons, and electromagnetic and hadronic calorimeters downstream of the target detect additional particles produced in the interaction.

Although the meson production mechanism considered here is also relevant to NA64, we focus on LDMX. The large number of electrons on target anticipated at LDMX and the relatively large photoproduction cross sections at its beam energies make it particularly well suited to searches for rare meson decays. Extending our calculation to the higher beam energies of NA64 would require an extrapolation of the nuclear photoproduction cross sections beyond the range in which we can reliably estimate them.

We distinguish three classes of meson decays according to the visible energy carried by their decay products.

\paragraph{Invisible decays:} We consider decays of the $\eta$ and $\eta'$ into particles that escape detection. The standard LDMX missing-momentum selection requires that more than $70\%$ of the incident electron energy be missing. Consequently, only photons in the high-energy tail of the bremsstrahlung spectrum contribute to this search. The photon must be emitted in the target so that the electron momentum can be measured before and after emission. The photon can subsequently produce a meson either in the target or in the downstream calorimeter. As we show below, most of the mesons available for the invisible search are produced in the calorimeter, as was also found for vector mesons in \cite{Schuster:2021mlr}. For incoherent production, the sensitivity depends on how often the recoiling nucleon escapes detection.

\paragraph{Visible decays:} We consider decays of the $\eta$ and $\eta'$ into a light scalar $S$ or axion-like particle $a$ that then promptly decays to an electron or muon pair. A scalar coupled to Standard Model fermions can be produced through $\eta/\eta' \to \pi^0 S$ and $\eta' \to \eta S$, while an axion-like particle can be produced through $\eta/\eta'\to \pppm a$. In each case, the signal is a narrow peak in the dilepton invariant mass distribution at the mass of the new particle. Reconstructing the charged decay products with the downstream tracking system requires that the parent meson be produced in the target. A dedicated visible trigger would, however, allow us to exploit a much broader range of bremsstrahlung photon energies than is accessible to the missing-momentum search.

\paragraph{Partially invisible decays:} Meson decays into both visible and invisible particles provide a third class of signatures. To satisfy the standard LDMX missing-momentum selection, the recoil electron and the visible meson decay products must together carry less than $30\%$ of the beam energy. This requirement restricts the fraction of the decay phase space accessible to the search. The finite angular acceptance of the detector also introduces backgrounds from fully visible decays in which one or more particles escape detection. A dedicated study of the signal acceptance and backgrounds would be needed to establish the sensitivity of LDMX to this channel. We therefore restrict our analysis to fully invisible and fully visible decays.

\section{Yields}\label{sec:yields}

The pseudoscalar meson yield is estimated using $N_{\eta/\eta'} = N_e \fbrem p_{\eta/\eta'}$. In this section, we will refine the estimate for the bremsstrahlung fraction and the photoproduction probability. We begin with the bremsstrahlung spectrum \ref{subsec:brem}, then discuss the photoproduction cross-section \ref{subsec:cross_section}, and compute the photoproduction probability \ref{subsec:photo_prob}.

\begin{table*}[t]
\centering
\renewcommand{\arraystretch}{1.5}
\setlength{\tabcolsep}{20pt}

\resizebox{\textwidth}{!}{%
\begin{tabular}{||c||c|c|c|c|c|c||}
\hline
\multirow{2}{*}{Run}
& \multicolumn{2}{c|}{LDMX benchmarks}
& \multirow{2}{*}{Search}
& \multirow{2}{*}{$\langle k\rangle$ (GeV)}
& \multirow{2}{*}{$f_{\rm brem}$}
& \multirow{2}{*}{$N_\gamma$} \\
\cline{2-3}
& $E_{\rm beam}$ (GeV) & EoT & & & & \\
\hline
\hline
\multirow{3}{*}{I}
& \multirow{3}{*}{$4$}
& \multirow{3}{*}{$4 \times 10^{14}$}
& Invisible
& $3.4$
& $0.03$
& $1.3 \times 10^{13}$
\\
\cline{4-7}
& & &
Visible, $\eta$
& $1.9$
& $0.17$
& $6.8 \times 10^{13}$
\\
\cline{4-7}
& & &
Visible, $\eta'$
& $2.5$
& $0.09$
& $3.8 \times 10^{13}$
\\
\hline
\multirow{3}{*}{II}
& \multirow{3}{*}{$8$}
& \multirow{3}{*}{$10^{16}$}
& Invisible
& $6.8$
& $0.03$
& $3.3 \times 10^{14}$
\\
\cline{4-7}
& & &
Visible, $\eta$
& $2.8$
& $0.25$
& $2.5 \times 10^{15}$
\\
\cline{4-7}
& & &
Visible, $\eta'$
& $3.7$
& $0.17$
& $1.7 \times 10^{15}$
\\
\hline
\end{tabular}%
}

\caption{Here, we list the benchmark values for each run and search. The photon energy $\langle k \rangle$ is calculated using \eqref{eq:kexpectation}, and the bremsstrahlung fraction $\fbrem$ is calculated using \eqref{eq:fbrem}. In both channels, $\kmax = \Ebeam$, as that is the maximum energy allowed. For the invisible searches, we use $\kmin = 0.7 \Ebeam$ since we need at least $70\%$ of the beam energy to be lost, and for the visible channels, $\kmin$ will be the the corresponding threshold energy for photoproduction from a free nucleon.}
\label{tab:ldmx_benchmarks}
\end{table*}

\subsection{Bremsstrahlung} \label{subsec:brem}

When a high-energy electron traverses a target, it radiates photons, a process known as bremsstrahlung. In the thin-target approximation, the bremsstrahlung spectrum is approximated by
\begin{equation}
\label{eq:brem_spectrum}
    \dv{\s}{k} = \left( \frac{A}{X_0 N_A} \right) \left( \frac{1}{k} \right) \left( \frac{4}{3} - \frac{4}{3} \left( \frac{k}{E} \right) + \left( \frac{k}{E} \right)^2 \right).
\end{equation}
In this expression, $k$ is the energy of the bremsstrahlung photon, $E$ is the energy of the electron, $N_A$ is the Avogadro number, $X_0$ is the radiation length of the target, and $A$ is the mass number of the target. Further details about energy loss by electrons in materials, can be found in chapter 34 of the PDG \cite{ParticleDataGroup:2026mpi}, and in \cite{RevModPhys.46.815,RevModPhys.49.421}. 

The bremsstrahlung fraction $\fbrem$, which is the expected number of photons per electron within a certain range of photon energies, is the result of integrating \eqref{eq:brem_spectrum} between the appropriate energy bounds,
\begin{equation}
\label{eq:fbrem}
    \fbrem = \left( \frac{N_A d}{A} \right) \int_{\kmin}^{\kmax} \dd{k} \dv{\s}{k}.
\end{equation}
For LDMX, the Tungsten target has a thickness $d = 0.1 X_0$.

We make a simplifying assumption of the photoproduction kinematics, by fixing the energy of all the photons. We choose an energy corresponding to a weighted average over the bremsstrahlung spectrum,
\begin{equation}
\label{eq:kexpectation}
    \langle k \rangle = \frac{\int_{k_{\text{min}}}^{k_{\text{max}}} k \dv{\s}{k} \dd{k}}{\int_{k_{\text{min}}}^{k_{\text{max}}} \dv{\s}{k} \dd{k}}.
\end{equation}
With the expressions \eqref{eq:fbrem} and \eqref{eq:kexpectation}, we can discuss the threshold values that are used for the invisible and visible searches. Threshold values of $\langle k \rangle$ and $\fbrem$ are tabulated in table \ref{tab:ldmx_benchmarks}.

For a more accurate estimate of the yield, the photoproduction cross-sections need to be convolved with the bremsstrahlung spectrum. Our constant energy assumption underestimates the photon yield by ignoring the larger fraction of lower energy photons, which have a higher photoproduction cross-section, a trend which is clear from figure \ref{fig:sigma_photoproduction}. This underestimate is more pronounced for the visible searches, where this is an underestimate by an order of magnitude. For invisible searches, however, we sample only from the tail of the distribution where the cross-section is very slowly varying, resulting in our estimate being within an $\mathcal{O}(1)$ factor of the convolved answer.

\subsection{Cross-sections} \label{subsec:cross_section}

\begin{figure*}[t]
\centering
\includegraphics[width=\textwidth]{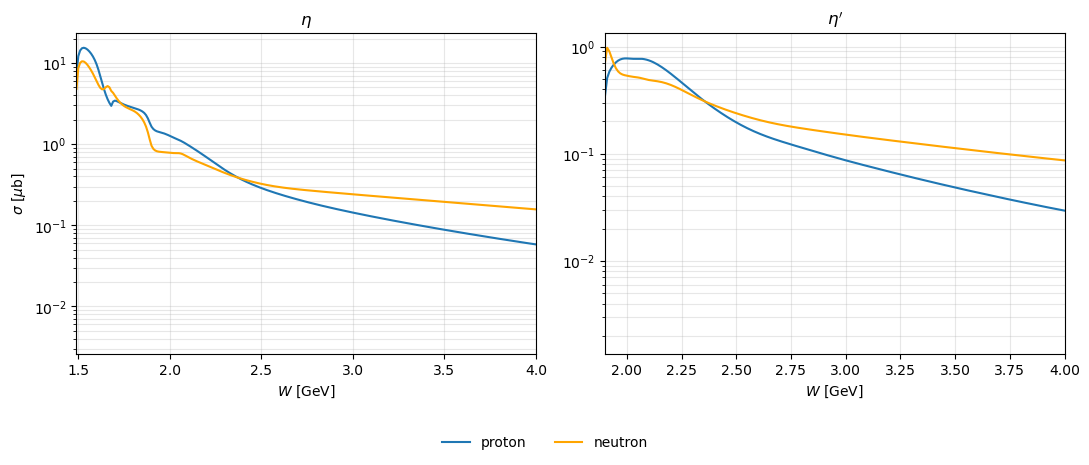}
\caption{Total cross-section for $\eta/\eta'$ photoproduction off of protons (blue) and neutrons (orange) for $W$, the CoM energy, up to $4$ GeV. These values are taken from the EtaMAID website. In the $3$ to $4$ GeV range, $\s_{\eta} \sim 0.1 \m$b, and $\s_{\eta'} \sim 0.01 \m$b.}
\label{fig:sigma_photoproduction}
\end{figure*}

The production process proceeds either coherently or incoherently, given the relative size of the momentum transfer $q$ compared to the inverse nuclear radius $\rnuc^{-1}$.

\paragraph{Coherent Production:} For $q \lesssim \rnuc^{-1}$ the photon does not resolve the individual nucleons and scatters from the nucleus as a whole, leaving it in its ground state, and this is coherent production \cite{Faeldt:1972db, Gevorkyan:2009ge}. In this regime, the kinetic energy imparted to the nucleus is $T_A \simeq q^2/2m_A \lesssim 1/(2 m_A \rnuc^2)$, which is around the MeV range for Carbon to keV for Tungsten, both of which are much lower than the GeV scale photon that is required for the photoproduction process. As a result, the meson carries away almost all of the photon energy and is produced at small angles, $\theta \lesssim (E_\gamma \rnuc)^{-1}$. Usually the coherent scattering production dominates over the incoherent production, since the nucleon amplitudes add coherently and the cross section scales as $A^{2}$, however, it has been experimentally observed that near threshold for $\eta$ production, the incoherent production dominates over the coherent production \cite{Krusche:1995zx}. This happens largely due to form factor suppression for pseudoscalars, and for a more detailed discussion, the reader is referred to \cite{Kaskulov:2011ab}.

\paragraph{Incoherent Production:} When $q \gtrsim \rnuc^{-1}$ the nuclear substructure is resolved and the photoproduction proceeds off of a single bound nucleon, and this is the incoherent process \cite{Paryev:2012sf}. The incoherent cross-section is constructed from the free nucleon production cross-sections, but corrected for the off-shell nature of the bound nucleons. The off-shell nature of the bound nucleons is accounted for by convolving the cross-sections with a spectral function, which describes the distribution of energies and momenta of bound nucleons in the nucleus. Free-nucleon photoproduction data for protons and neutrons extend to $E_\gamma \simeq 2.5$ GeV \cite{Krusche:2014ava}, and recently, for protons up to photon energies of $4.7$ GeV \cite{CLAS:2020vpr}. Because of the lack of data for $\eta$ photoproduction from neutrons, and for the photoproduction of $\eta'$ mesons, we instead use cross-sections computed by the EtaMAID collaboration \cite{Tiator2016, Tiator2018}, which uses a reggeized isobar model in which the resonance region is described by a sum of nucleon resonances, and the high-energy region by Regge exchange. The relevant data is evaluated with the public EtaMAID interface \cite{EtaMAID2018web}, up to its stated limit of $E_\gamma = 10$ GeV. We note that for photon energies of around $4.7$ as in the CLAS data, \cite{CLAS:2020vpr}, the EtaMAID model is in good agreement. However, at higher energies, it was noted in \cite{osti_1768406} that there are large discrepancies between measured data and EtaMAID for CoM energy $W > 4.6$ GeV. In our analysis, the highest value of $W$ that we sample is $\sim 3.8$ GeV, so we expect the EtaMAID results to be reliable. The EtaMAID calculations of the total cross-section in the relevant energy range are plotted in figure \ref{fig:sigma_photoproduction}. For a review of $\eta$, and $\eta'$ photoproduction, and related processes, the reader is referred to \cite{Krusche:2014ava}. Details about this calculation and a discussion of the approximations are in appendix \ref{app:cross_section_calc}.

\subsection{Photoproduction Probability} \label{subsec:photo_prob}

Given the cross-sections above, the photoproduction probability is
\begin{equation}
\label{eq:photo_prob}
    p^{\rm coh/inc}_{\eta/\eta'} = \int_0^\infty \dd{x} \exp\left(-\int_0^x \dd{x'} \frac{7\rho(x')}{9X_0(x')}\right)
    \frac{\rho(x)}{m_p} \frac{\sigma^{\rm coh/inc}_{\eta/\eta'}}{A},
\end{equation}
where $\rho(x)$ is the mass density, $X_0(x)$ the radiation length, $\sigma^{\rm coh/inc}_{\eta/\eta'}$ is the total coherent/incoherent photoproduction cross section for $\eta/\eta'$ respectively, $A$ is the mass number, and $m_p$ is the proton mass. The exponential accounts for the attenuation of the primary photon flux, which is dominated by conversion of photons into $\epem$ pairs in the Coulomb field of the nuclei, for which the mean free path is well approximated by $9X_0/7$. The second factor is the differential interaction probability per unit length, which is the product of the number density of target nuclei and the photoproduction cross-section.

Using the bremsstrahlung fraction in \eqref{eq:fbrem}, the photoproduction probability \eqref{eq:photo_prob}, and the EoT values at each run in table \ref{tab:ldmx_benchmarks}, we have all the necessary quantities to compute the total pseudoscalar yield. With the yield, we now turn to projecting the constraints for the visible and invisible channels.

\section{Constraints on Invisible Decays} \label{sec:inv_constraints}

\tikzset{
  pics/nucleus/.style={code={
    \foreach \x/\y in {-0.093/0.025, 0.092/-0.015, -0.038/-0.090, 0.027/0.080}
      \draw [thick, fill=gray] (\x,\y) circle (1.4mm);
  }},
}
\begin{figure}[H]
\centering
\resizebox{0.8\linewidth}{!}{%
\begin{tikzpicture}[thick, x=0.8cm, y=0.8cm] 
  \begin{feynman}[arrow size=1pt]   
    \vertex [label=above:\(e^-\)] (e1) at (-0.40, -0.2);
    \vertex (a)  at (0.99, -0.2);
    \vertex (b)  at (1.75,  0);
    \vertex (e2) at (2.80,  0.615);
    \vertex (g1) at (2.77,  0);
    \vertex (n1) at (1.22, -1.02);            
    \vertex (g2) at (3.48,  0);
    \vertex (c)  at (4.50,  0);
    \vertex (x)  at (5.51,  0);               
    \vertex (d)  at (6.51,  0);
    \vertex [label=above:\(\psi\)]            (p1) at (7.52,  0.18);
    \vertex [label=below:\(\overline{\psi}\)] (p2) at (7.52, -0.18);
 
    \diagram* {
      (e1) -- [fermion] (a) -- [fermion] (b) -- [fermion] (e2),
      (a)  -- [photon] (n1),
      (b)  -- [photon, edge label'=\(\gamma\)] (g1),
      (g2) -- [photon] (c)
           -- [scalar, edge label=\(P\)] (x)
           -- [photon, edge label=\(S/a\)] (d),
      (d)  -- [fermion] (p1),
      (d)  -- [anti fermion] (p2),
    };
  \end{feynman}
 
  \node at (2.45, 0.61) {\(e^-\)};                 
  \node at (3.12, 0) {\({\cdot}{\cdot}{\cdot}\)};  
  \draw [double] (c) -- (4.76, -0.98);             
  \draw (x) ++(-2.8pt,-2.8pt) -- ++(5.6pt, 5.6pt)  
        (x) ++(-2.8pt, 2.8pt) -- ++(5.6pt,-5.6pt);
  \pic at (1.27, -1.17) {nucleus};   \node [left]  at (1.10, -1.18) {\(Z\)};
  \pic at (4.76, -0.98) {nucleus};   \node [right] at (4.92, -0.98) {\(Z'\)};
  \draw [dotted] (3.98, 1.25) -- (3.98, -1.17); 
  \draw [dotted] (3.98, 1.25) -- (3.98, -1.45);    
  \node [below] at (3.98, -1.45) {calorimeter};
  \draw [dashed] (0.52, 1.25) -- (0.52, -1.45);    
  \node [below] at (0.52, -1.45) {target};
\end{tikzpicture}%
}
\caption{A schematic of the process that contributes to the invisible process. The BSM state must itself be long lived, or decay states that are.}
\label{fig:inv_diag}
\end{figure}
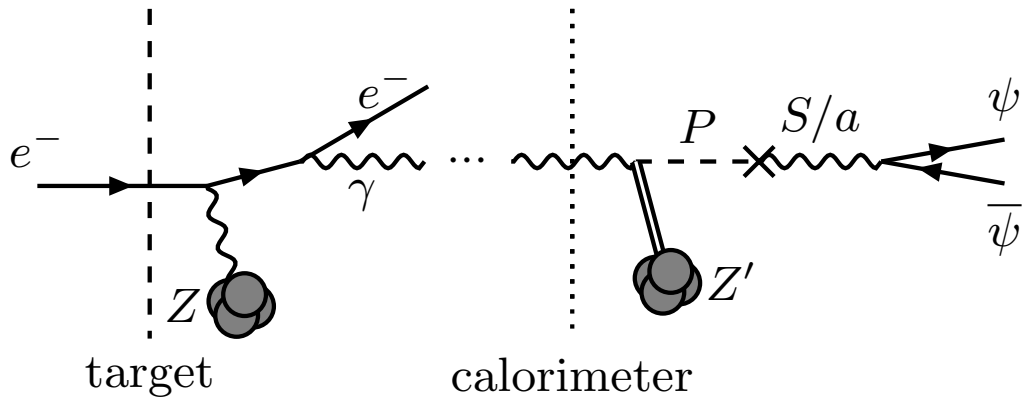

In this search we look for decays to invisible states. We discuss the detector backgrounds \ref{subsec:det_bkg}, irreducible Standard Model backgrounds \ref{subsec:SM_bkg}, and finally compute the projected constraints \ref{subsec:inv_constraints}.

\subsection{Detector Backgrounds} \label{subsec:det_bkg}
The LDMX detector is designed to reject photonuclear backgrounds. This is a non-issue for a coherently produced meson, since the nucleus recoils with low energies and does not reach any active material in the detector. The incoherent channel is accompanied by the ejection of a nucleon from the target nucleus. Since this channel dominates the pseudoscalar production at LDMX, the signal efficiency is set by the probability of this recoil escaping the vetoes applied at the detector to reject photonuclear backgrounds. A proton with $\sim 200$ MeV leaves a charged track that is similar to one left by a kaon \cite{LDMX:2019gvz}, resulting in the triggering of the kaon veto. To estimate the fraction of events that survive the veto, we only consider those events where the ejected proton does not trigger the veto. For neutrons, the veto efficiency for wide angle low energy events is marginal \cite{LDMX:2019gvz}. However, in order to be conservative, we estimate a veto for neutrons using the same approach as we would for a proton. 

Another source of background is from neutron or photon emission from the de-excitation of a nucleus from which a nucleon is ejected. In both these cases, the ejected neutrons and photons are expected to be soft, and under the veto thresholds. We ignore these backgrounds in this analysis, noting that an in-situ test is the only way to resolve this.

The total yield can be approximated using $N^{\rm inv}_{\eta/\eta'} = N_{\rm coh} + \epsilon_{\rm veto} N_{\rm inc}$. A detailed discussion of the estimation of the vetoes is deferred to the appendix \ref{app:veto_calc}, and for a discussion on LDMX detector backgrounds, the reader is referred to \cite{LDMX:2019gvz}.

\subsection{Standard Model Backgrounds} \label{subsec:SM_bkg}
The SM events involving decays to neutrinos, can contribute to this signal, since neutrinos are invisible to the LDMX calorimeters. While $\eta/\eta' \to \n \bar \n$ has not been measured, it is expected to be highly suppressed, the argument for which follows from \cite{Arnellos:1981bk}, where it is pointed out that $\G (\pi^0 \to \n \bar\n) \propto m_\n^2$. Besides the decay to a neutrino pair, there is also the decay channel to four neutrinos, $\eta/\eta' \to \n \bar \n \n \bar \n$ which is limited by phase-space and weak coupling. Furthermore, following \cite{Gao:2018seg}, the branching ratio for the four neutrino process can be estimated as $(G_F^4 m_{\eta/\eta'}^8)/\alpha_{\rm EM}^2 \times \br(\eta/\eta' \to \g \g) \sim 10^{-18}$. Therefore, we can ignore the SM backgrounds to invisible decays.

\subsection{Constraints} \label{subsec:inv_constraints}

\begin{table*}[t]
\centering
\renewcommand{\arraystretch}{1.5}
\setlength{\tabcolsep}{2pt}

\resizebox{\textwidth}{!}{%
\begin{tabular}{||c||c|c|c|c|c|c|c|c|c|c||}
\hline
\multirow{2}{*}{Run}
& \multirow{2}{*}{Meson}
& \multirow{2}{*}{$N_{\rm coh}$}
& \multirow{2}{*}{$N_{\rm inc}$}
& \multicolumn{2}{c|}{Veto}
& \multicolumn{2}{c|}{$N^{\rm inv}_{\eta/\eta'}$}
& \multicolumn{2}{c|}{Projected Constraint}
& \multirow{2}{*}{\renewcommand{\arraystretch}{1}%
   \begin{tabular}{@{}c@{}}Current\\constraint\end{tabular}} \\
\cline{5-10}
& & &
& $50$ (MeV) & $200$ (MeV)
& $50$ (MeV) & $200$ (MeV)
& $50$ (MeV) & $200$ (MeV)
& \\
\hline
\hline
\multirow{2}{*}{I}
& $\eta$
& $5.4 \times 10^{4}$
& $9.8 \times 10^{6}$
& $0.2$
& $0.6$
& $2.3 \times 10^{6}$
& $5.9 \times 10^{6}$
& $1.1 \times 10^{-6}$
& $4.1 \times 10^{-7}$
& $2.4 \times10^{-5}$ \cite{BESIII:2025inv}
\\
\cline{2-11}
& $\eta'$
& $2.9 \times 10^{4}$
& $9.0 \times 10^{6}$
& $0.2$
& $0.5$
& $1.5 \times 10^{6}$
& $4.9 \times 10^{6}$
& $1.7 \times 10^{-6}$
& $5.0 \times 10^{-7}$
& $2.1\times10^{-4}$ \cite{NA64:2024inv}
\\
\hline
\multirow{2}{*}{II}
& $\eta$
& $6.4 \times 10^{6}$
& $1.3 \times 10^{8}$
& $0.4$
& $0.8$
& $5.3 \times 10^{7}$
& $1.1 \times 10^{8}$
& $4.6 \times 10^{-8}$
& $2.3 \times 10^{-8}$
& $2.4 \times10^{-5}$ \cite{BESIII:2025inv}
\\
\cline{2-11}
& $\eta'$
& $8.4 \times 10^{5}$
& $9.7 \times 10^{7}$
& $0.4$
& $0.8$
& $3.7 \times 10^{7}$
& $7.5 \times 10^{7}$
& $6.7 \times 10^{-8}$
& $3.2 \times 10^{-8}$
& $2.1 \times10^{-4}$ \cite{NA64:2024inv}
\\
\hline
\end{tabular}%
}

\caption{Tabulated yields, projected constraints and current constrains on $\eta/\eta' \to$ inv channels at each run at LDMX. Veto efficiencies, accepted yields, total yields, and constraints are shown for thresholds $T_v=50$ and $200$~MeV. The projected constraints are computed using \eqref{eq:inv_constraint}, and a plot corresponding to this data is figure \ref{fig:inv_constraint}.}
\label{tab:inv_constraints}
\end{table*}

\begin{figure}[h]
\centering
\includegraphics[width=\columnwidth]{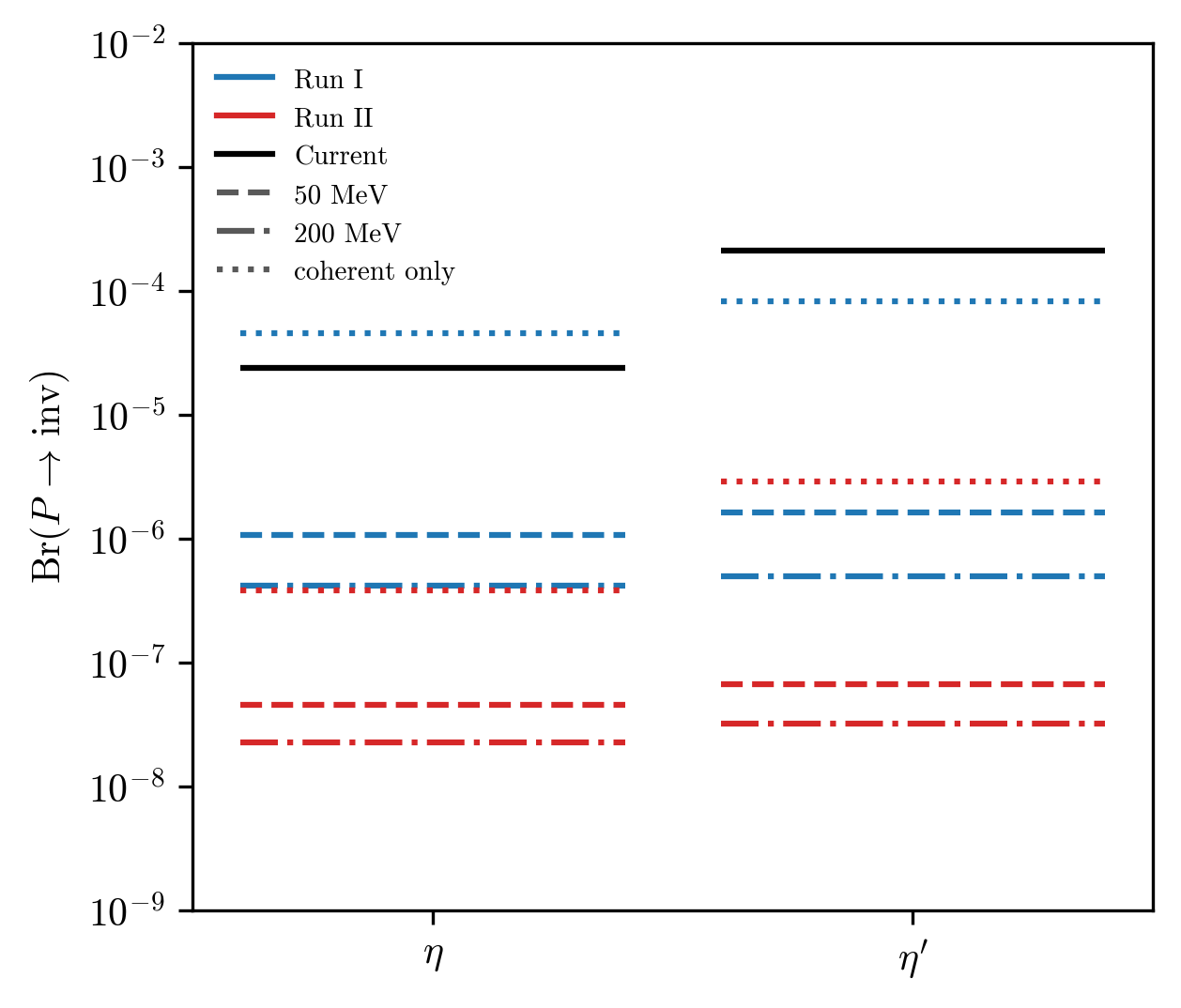}
\caption{The current best bounds, and our projected constraints are in table \ref{tab:inv_constraints}. The projected constraints are plotted assuming a 50 MeV veto cutoff, a 200 MeV veto cutoff, and coherent only with no veto cutoff. In the most conservative case, coherent yield only, we beat the best current constraints by at least an order of magnitude in Run II.}
\label{fig:inv_constraint}
\end{figure}

Assuming no observed or background events, and a yield as estimated in \ref{subsec:det_bkg}, we derive a bound at the $90\%$ confidence level using the Feldman-Cousins \cite{Feldman:1997qc} approach
\begin{equation}
\label{eq:inv_constraint}
    \br(\eta/\eta' \to \text{inv}) \leq \frac{2.44}{N^{\rm inv}_{\eta/\eta'}}.
\end{equation}
The constraints are presented in figure \ref{fig:inv_constraint}, and listed in table \ref{tab:inv_constraints}. For this calculation, we assume the benchmark LDMX values in table \ref{tab:ldmx_benchmarks} and consider the fraction of events wherein the ejected nucleon has energy less than $50$ MeV and $200$ MeV. These fractions at a variety of energy cut-offs can be found in \ref{tab:veto_vals}.

\section{Constraints on Visible Decays} \label{sec:vis_constraints}

\begin{figure}[H]
\centering
\resizebox{0.8\linewidth}{!}{%
\begin{tikzpicture}[thick, x=0.8cm, y=0.8cm]   
  \begin{feynman}[arrow size=1pt]   
    \vertex [label=above:\(e^-\)] (e1) at (-0.40, -0.2);
    \vertex (a)  at (0.99, -0.2);
    \vertex (b)  at (1.75,  0);
    \vertex (e2) at (2.80,  0.615);
    \vertex (n1) at (1.22, -1.02);            
    \vertex (c)  at (3.50,  0);
    \vertex (v)  at (4.95,  0);               
    \vertex [label=above:SM] (s) at (7.30, 0.38);   
    \vertex (d)  at (6.05, -0.18);            
    \vertex [label=above:SM]            (p1) at (7.45, -0.22);
    \vertex [label=below:SM] (p2) at (7.45, -0.62);
 
    \diagram* {
      (e1) -- [fermion] (a) -- [fermion] (b) -- [fermion] (e2),
      (a)  -- [photon] (n1),
      (b)  -- [photon, edge label'=\(\gamma\)] (c)
           -- [scalar, edge label=\(P\)] (v),
      (v)  -- [plain] (s),
      (v)  -- [photon, edge label'=\(S/a\)] (d),
      (d)  -- [fermion] (p1),
      (d)  -- [anti fermion] (p2),
    };
  \end{feynman}
 
  \node at (2.45, 0.61) {\(e^-\)};                 
  \draw [double] (c) -- (3.76, -0.98);             
  \pic at (1.27, -1.17) {nucleus};   \node [left]  at (1.10, -1.18) {\(Z\)};
  \pic at (3.76, -0.98) {nucleus};   \node [right] at (3.92, -0.98) {\(Z'\)};
  \draw [dashed] (0.52, 1.25) -- (0.52, -1.45);    
  \node [below] at (0.52, -1.45) {target};
  \draw [dashed] (4.55, 1.25) -- (4.55, -1.45);    
  \node [below] at (4.55, -1.45) {target};
  \draw [dotted] (6.45, 1.25) -- (6.45, -1.45);    
  \node [below] at (6.45, -1.45) {calorimeter};
\end{tikzpicture}%
}
\caption{A schematic of the process that contributes to the visible process. The BSM states are short lived and decay to SM states.}
\label{fig:vis_label}
\end{figure}
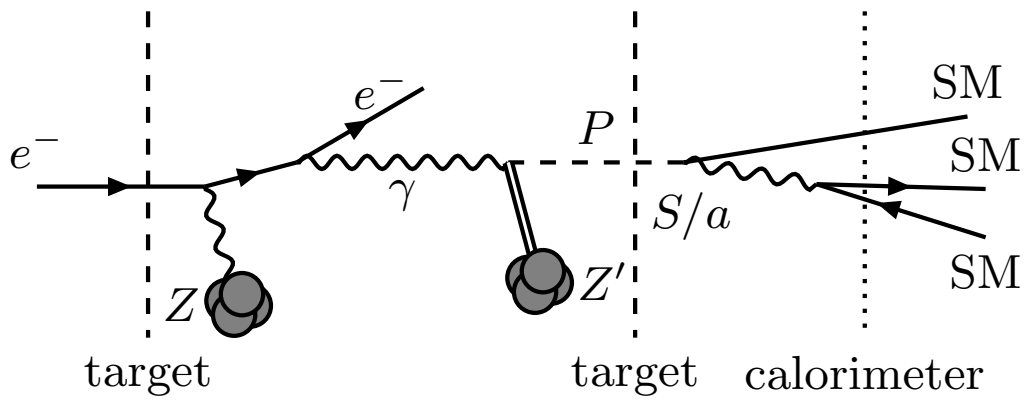

We consider visible decays of the form $\eta/\eta'\to X (S/a \to \lplm)$, where $X$ denotes the accompanying Standard Model particle(s) and $l = e,\mu$. The scalar $S$ or axion-like particle $a$ is produced on shell and decays promptly, giving rise to a narrow peak in the dilepton invariant mass distribution at the mass of the new particle. The sensitivity of this search depends on the fraction of decays for which all final-state particles can be reconstructed and the number of background events within the invariant mass window surrounding the signal. For a detailed discussion of visible searches at LDMX, see \cite{Gaiser:2026kkx, LDMX:2025bog}. 

We estimate the signal acceptance \ref{subsec:acceptance} and backgrounds \ref{subsec:bkg}, and combine these results to project the sensitivity to rare meson decays in section \ref{subsec:vis_constraints}.

\subsection{Acceptance} \label{subsec:acceptance}
The forward boost of the photoproduced $\eta$ and $\eta'$ mesons allows a substantial fraction of their decay products to enter the downstream tracking and calorimeter systems. The acceptance depends on the energy and production angle of the parent meson, the mass of the new particle and the kinematics of the decay. We estimate this acceptance by generating decay events in the parent meson rest frame and boosting the final-state particles into the laboratory frame. We then impose two sets of requirements on the decay products to account for the angular coverage of the detector and the minimum momenta required for reconstruction.

\paragraph{Angular cuts:} We require all charged decay products to lie within $40^\circ$ of the beam axis so that they traverse the downstream tracking and calorimeter systems. In channels containing a $\pi^0$ or an $\eta$ in the final state, we reconstruct the neutral meson through its decay to two photons. To account for the smaller angular coverage of the electromagnetic calorimeter, we require each photon to lie within $30^\circ$ of the beam axis.

\paragraph{Momentum and energy cuts:} Motivated by the single-particle tracking efficiencies shown in figure 4.51 in \cite{LDMX:2025bog}, we require electrons and positrons to have momenta above 100 MeV and charged pions to have momenta above 200 MeV. In the absence of a corresponding study of the muon tracking efficiency, we adopt the same momentum threshold for muons as for charged pions. We also require each photon to have an energy above 100 MeV for reconstruction in the electromagnetic calorimeter. For the purposes of this sensitivity estimate, we assume unit reconstruction efficiency for particles satisfying these angular and momentum requirements.

Accounting for these requirements, the effective number of mesons available for a visible decay search is
\begin{align}
\label{eq:vis_yield}
    N^{\rm vis}_{\eta/\eta'} (m_{a/S}) &= \br \left(X \to \g \g \right) \nonumber \\
    & \times \left( \epsilon_{\rm coh} (m_{a/S}) N_{\rm coh} + \epsilon_{\rm inc} (m_{a/S}) N_{\rm inc} \right),
\end{align}
where $N_{\rm coh}$ and $N_{\rm inc}$ are the numbers of mesons produced coherently and incoherently in the target. The corresponding acceptance factors, $\epsilon_{\rm coh}$ and $\epsilon_{\rm inc}$, give the fraction of decays for which all final-state particles satisfy the angular and momentum requirements described above. Since the decay kinematics depend on the mass of the new particle, we evaluate these acceptance factors over the kinematically allowed range of scalar and axion-like particle masses. For channels with $X = \pi^0, \eta$, we include the branching fraction for $X \to \g \g$. For $X= \pppm$, we set this factor to unity. Appendix \ref{app:acceptance_calc} describes the calculation of the acceptance factors in detail.

\subsection{Backgrounds} \label{subsec:bkg}
Two classes of Standard Model processes can contribute to the background in these searches. Electromagnetic production of lepton pairs can mimic the signal, but can be suppressed by requiring that the reconstructed final-state invariant mass be consistent with the mass of the parent meson. Standard Model decays of the $\eta$ and $\eta'$ into the same final state as the signal constitute an irreducible background. These decays produce a continuous dilepton invariant mass distribution beneath the narrow resonance expected from the decay of a new particle.

\paragraph{Reducible backgrounds:} Electromagnetic production of lepton pairs in the target, including contributions from Bethe--Heitler and radiative trident processes and their interference, can give rise to backgrounds in the visible decay searches. These events need not reconstruct the mass of the parent meson. We therefore require that the invariant mass of the reconstructed final state, $m(X \lplm)$, be consistent with the mass of the $\eta$ or $\eta'$, as appropriate.

\paragraph{Irreducible backgrounds:} Standard Model decays of the form $\eta/\eta'\to X \lplm$ produce the same final state as the signal. To estimate the number of these events within a narrow resonance of mass $m_a$, we integrate the normalized Standard Model dilepton invariant mass distribution, $\mathcal{P}(m_{ll})$, over a signal window centered on $m_{a/S}$. The fraction of background events in this window is
\begin{equation}
    F(m_{a/S})=\int_{m_{a/S} (1-nr)}^{m_{a/S} (1+nr)} \dd{m_{ll}} \mathcal{P}(m_{ll}).
\end{equation}
Here $r = \s_m/m_{a/S}$ is the fractional dilepton mass resolution, where $\s_m$ is the standard deviation of the reconstructed signal mass distribution, and $n$ specifies the half-width of the signal window in units of $\s_m$. We adopt $n = 2$ and consider two benchmark mass resolutions, $r = 1\%$ and $5\%$. The expected number of Standard Model background events in the signal window is
\begin{align}
\label{eq:n_bkg}
    N_{\rm bkg} &= N^{\rm vis}_{\eta/\eta'} \times F \times \br \left( \eta/\eta' \to X \lplm \right).
\end{align}
In estimating the signal and background yields, we assume unit reconstruction efficiency for events satisfying the acceptance requirements of section \ref{subsec:acceptance}. We also neglect particle misidentification, which we expect to occur at the percent level. A more precise assessment of these effects would require a dedicated detector simulation, and is beyond the scope of this study.

\subsection{Constraints on Decay Channels} \label{subsec:vis_constraints}

We now combine the estimated meson yields, acceptance factors and backgrounds to project the sensitivity of LDMX to the visible decay channels introduced in section \ref{sec:meson_physics}. The scalar searches benefit from the small Standard Model branching fractions into the corresponding final states. For axion-like particles, the larger irreducible backgrounds make the sensitivity more dependent on the experimental dilepton mass resolution. We discuss these two classes of searches separately in sections \ref{subsubsec:scalar_constraints} and \ref{subsubsec:axion_constraints}, respectively.


\begin{figure*}[t]
\centering
\includegraphics[width=\textwidth]{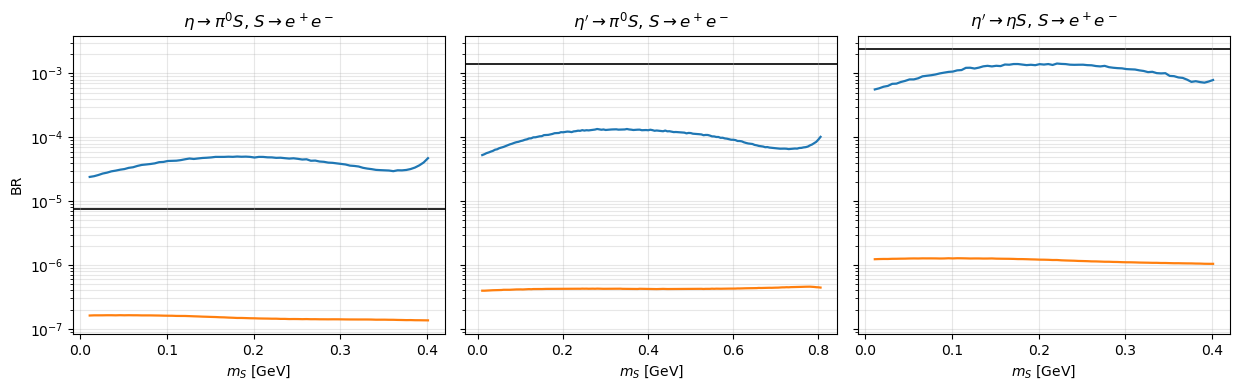}
\includegraphics[width=\textwidth]{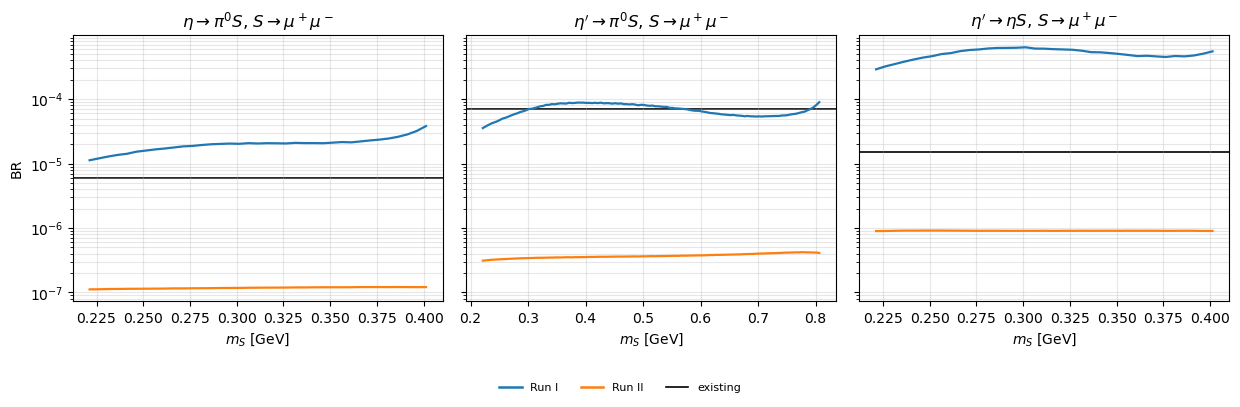}
\caption{Projected 90\% confidence level upper limits on the product of branching fractions $\br(P\to XS)\br(S\to\lplm)$ as a function of the scalar mass $m_S$, assuming prompt scalar decays, no backgrounds and no observed events. The upper and lower rows correspond to electron and muon pairs, respectively. From left to right, the production channels are $\eta/\eta' \to \pi^0 S$, and $\eta' \to \eta S$. The blue and orange curves show the projected sensitivities for Runs I and II, respectively. The horizontal gray lines indicate the existing upper limits on the corresponding three-body branching fractions listed in table \ref{tab:2body_decay_limits}. The mass dependence of the projected limits reflects the variation in signal acceptance discussed in figure \ref{fig:vis_acc} of appendix \ref{app:acceptance_calc}.}
\label{fig:vis_2body_constraint}
\end{figure*}

\subsubsection{Decays to Scalars} \label{subsubsec:scalar_constraints}
We consider six decay channels involving a light scalar $S$, corresponding to the three production modes $\eta/\eta' \to \pi^0 S$, and $\eta' \to \eta S$, followed by $S \to \epem/\mpmm$. The maximum accessible scalar mass is set by the mass difference between the parent and daughter mesons. In particular, the decay $\eta' \to \pi^0 S$ extends the scalar mass reach to approximately 820 MeV, roughly twice that accessible through either of the other two production modes.

Existing experimental searches constrain the branching fractions for the corresponding three-body decays, $\eta/\eta' \to \pi^0 \lplm$ and $\eta' \to \eta \lplm$, as summarized in table \ref{tab:2body_decay_limits} using \cite{WASA:2018pi0ee, CLEO:2000, Dzhelyadin:1981}. These limits apply to the integrated branching fractions and are therefore shown as horizontal lines in figure \ref{fig:vis_2body_constraint} for comparison with our projected sensitivity. Assuming no backgrounds and no observed events, we obtain the projected $90\%$ confidence level upper limits using the same Feldman-Cousins prescription as in \eqref{eq:inv_constraint}, with the effective meson yield given by \eqref{eq:vis_yield}. The dependence of the projected limits on the scalar mass arises from the variation of the signal acceptance with the decay kinematics. For Run II, we project improvements of up to three orders of magnitude over existing branching-fraction limits, with the largest gains in channels for which current experimental constraints are relatively weak.

\begin{table}[h]
\centering
\renewcommand{\arraystretch}{1.5}
\setlength{\tabcolsep}{10pt}
\begin{tabular}{||c||c|c||}
\hline
Decay channel & \shortstack{Branching fraction\\upper limit} & Reference \\
\hline
\hline
$\eta \to \pi^0 \epem$   & $< 7.5 \times 10^{-6}$ & \cite{WASA:2018pi0ee} \\
\hline
$\eta' \to \pi^0 \epem$  & $< 1.4 \times 10^{-3}$ & \cite{CLEO:2000} \\
\hline
$\eta \to \pi^0 \mpmm$   & $< 6 \times 10^{-6}$   & \cite{Dzhelyadin:1981} \\
\hline
$\eta' \to \pi^0 \mpmm$  & $< 7 \times 10^{-5}$   & \cite{Dzhelyadin:1981} \\
\hline
$\eta' \to \eta \epem$   & $< 2.4 \times 10^{-3}$ & \cite{CLEO:2000} \\
\hline
$\eta' \to \eta \mpmm$   & $< 1.5 \times 10^{-5}$ & \cite{Dzhelyadin:1981} \\
\hline
\end{tabular}
\caption{Existing upper limits on the branching fractions for $\eta$ and $\eta'$ decays into a neutral pseudoscalar meson and an electron or muon pair. The limits on the electron channels are from WASA-at-COSY \cite{WASA:2018pi0ee} and CLEO \cite{CLEO:2000}. The limits on the muon channels are from \cite{Dzhelyadin:1981} and are based on measurements at IHEP. These limits are shown for comparison with the projected LDMX sensitivities in figure \ref{fig:vis_2body_constraint}.}
\label{tab:2body_decay_limits}
\end{table}

\subsubsection{Decays to axion-like particles} \label{subsubsec:axion_constraints}

\begin{figure*}[t]
\centering
\includegraphics[width=\textwidth]{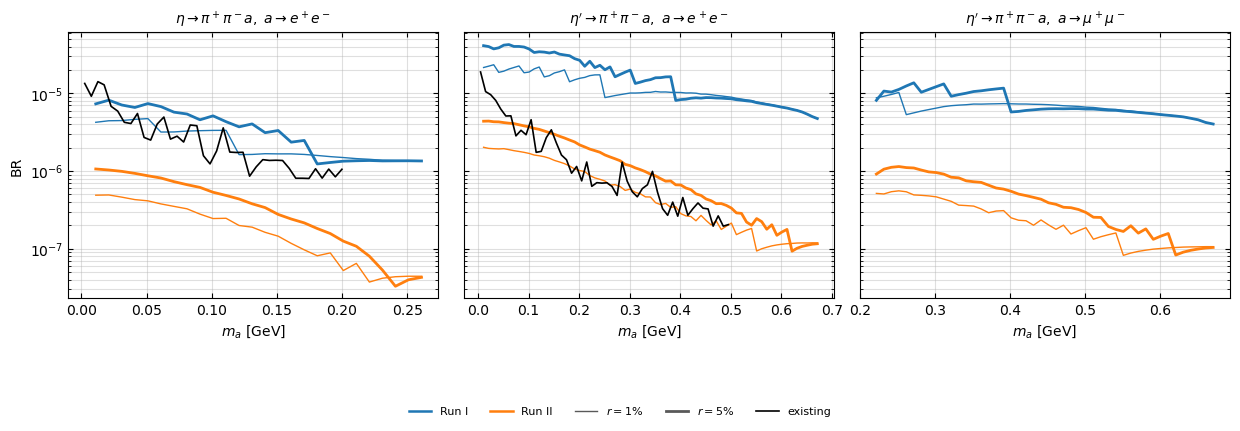}
\caption{Median expected 90\% confidence level upper limits on the product of branching fractions $\br(P\to \pppm a)\br(a\to\lplm)$ as a function of the axion-like particle mass $m_a$, assuming prompt decays and the Standard Model backgrounds estimated using \eqref{eq:n_bkg}. From left to right, the panels show the $\eta$ and $\eta'$ electron channels and the $\eta'$ muon channel. The blue and orange curves correspond to Runs I and II, respectively. Thin and thick curves indicate fractional dilepton mass resolutions of 1\% and 5\%, respectively. The black curves show the existing BESIII limits~\cite{BESIII:2025cky,BESIII:2024alp}. The corresponding signal acceptance factors are shown in figure \ref{fig:vis_acc} of appendix \ref{app:acceptance_calc}.}
\label{fig:vis_3body_constraint}
\end{figure*}

We consider three channels involving an axion-like particle $a$, namely $\eta/\eta' \to \pppm (a \to \epem)$ and $\eta' \to \pppm (a \to \mpmm)$. The dominant irreducible backgrounds arise from the Standard Model decays $\eta/\eta' \to \pppm \lplm$. We obtain the dilepton invariant mass distribution for $\eta \to \pppm \epem$ from the chiral perturbation theory calculation in \cite{Picciotto:1993aa}, where invariant masses are expressed in units of the $\eta$ mass. For the $\eta'$ channels, we approximate the background distributions using the same functional form, with the appropriate substitutions for the parent meson and lepton masses, and by accounting for the $\rho$ decay width. 

Additional backgrounds to the electron channels arise from the Dalitz decays of $\eta/\eta' \to \pppm \pi^0$ or $\eta' \to \pppm \eta$, followed by $\pi^0/\eta \to \epem \g$. If the photon escapes detection, these events can satisfy the parent-meson invariant mass requirement when the photon carries sufficiently little energy. We neglect these contributions in our projections, having estimated that they do not significantly affect the order of magnitude of the projected sensitivity.

The BESIII collaboration has searched for axion-like particles in the electron channels of both $\eta$ \cite{BESIII:2025cky} and $\eta'$ \cite{BESIII:2024alp} decays. These searches constrain the product of branching fractions $\br(P \to \pppm a)\br(a \to \epem)$, normalized to the measured branching fraction for $P \to \pppm \epem$. To obtain the existing limits shown in figure \ref{fig:vis_3body_constraint}, we digitize the published exclusion curves and multiply the reported ratios by the corresponding Standard Model branching fractions. The HADES collaboration has also reported progress on a search for axion-like particles in $\eta \to \pppm \epem$ decays \cite{Zielinski:2026lqa}. We are unaware of existing limits on the corresponding resonant dimuon channel, $\eta' \to \pppm (a \to \mpmm)$.

For each axion-like particle mass, we estimate the number of Standard Model background events in the dilepton invariant mass window using \eqref{eq:n_bkg}. We then use the Feldman-Cousins prescription \cite{Feldman:1997qc} to obtain the median expected 90\% confidence level upper limit on the product of branching fractions $\br(P\to \pppm a)\br(a\to\lplm)$ under the background-only hypothesis. Figure \ref{fig:vis_3body_constraint} shows the projected limits for Runs I and II, assuming fractional dilepton mass resolutions of $1\%$ and $5\%$.

For $\eta \to \pppm (a \to \epem)$, we project that Run II can improve on existing limits by approximately an order of magnitude over part of the accessible mass range. For the corresponding $\eta'$ decay, the projected sensitivity is comparable to existing limits over portions of the mass range, particularly for the more optimistic mass resolution. The decay $\eta' \to \pppm (a \to \mpmm)$ offers an additional opportunity to probe axion-like particles with couplings to muons. In all three channels, improving the dilepton mass resolution reduces the number of irreducible background events in the signal window and extends the sensitivity of the search.

\section{Outlook} \label{sec:outlook}
We studied the photoproduction of $\eta$ and $\eta'$ mesons at LDMX and estimated the sensitivity of the experiment to their rare decays. We used Glauber form factors to describe coherent production on nuclei and EtaMAID cross sections for photoproduction on free protons and neutrons to estimate the incoherent yield. For both mesons, we project sensitivity to invisible branching fractions of order $10^{-8}$, roughly three orders of magnitude below current limits. For the visible decays of prompt scalars, the channels we studied have negligible irreducible backgrounds, and we project that Run II can improve on current limits across the full mass range studied in each channel. The reach for axion-like particles varies more widely because Standard Model decays can produce the same final states. In the search for $\eta \to \pppm (a \to \epem)$, for example, we project an improvement of about an order of magnitude over part of the axion mass range. In other channels, existing limits remain stronger.

The largest uncertainty in our meson yields comes from the scarcity of measurements of $\eta$ and $\eta'$ photoproduction on nuclei at the photon energies relevant to LDMX. As discussed in appendix \ref{app:cross_section_calc}, we extrapolate the EtaMAID cross sections into this energy range, with particularly large uncertainties for neutrons. We also have limited data to constrain coherent production and use a simplified description of nuclear structure. Where possible, we chose conservative assumptions in estimating the yields. To estimate the meson kinematics, we use a representative photon energy and the median production angle at the corresponding photon-nucleon CoM energy, as shown in section \ref{subsec:brem}. Measurements on nuclear targets at LDMX energies would help constrain the production rates. A simulation that samples the bremsstrahlung spectrum and the angular distributions at each photon energy would result in a more accurate estimate of the yields and acceptances.

Achieving percent-level accuracy in the projected sensitivity would require both improved photoproduction data and a detailed simulation of the detector response. For invisible decays, a central question is how often the recoil nucleon and any other products of nuclear breakup escape detection, and a detailed assessment of the recoil veto is beyond the scope of this study. For visible decays, we assume that a dedicated trigger can record the events of interest, and developing such a trigger and measuring its efficiency are important next steps. Within the geometric acceptance, we also assume unit detection efficiency for signal and background events and neglect particle misidentification. Only in situ measurements of the muon tracking efficiency and of pion-muon misidentification can improve upon these assumptions.

Our visible searches target a narrow peak in the dilepton invariant mass from the prompt decay of a new particle. The same meson sample could also be used to search for rare decays without requiring such a peak. Our estimates suggest that LDMX could improve on existing limits for $\eta/\eta' \to \pi^0 \lplm $ and $\eta' \to \eta \epem$. For the charged-lepton flavor violating decays $\eta/\eta' \to e^\pm \mu^\mp$, LDMX could match or modestly improve on current limits. Quantifying the reach in each channel will require estimates of the signal acceptance, detection efficiency and backgrounds over the full decay phase space.

Several $\eta$ and $\eta'$ factories have been proposed, including REDTOP \cite{REDTOP:2026}, the Super Charm--Tau Factory in Novosibirsk \cite{Barnyakov:2020vob}, the $\eta$ factory at HIAF \cite{Chen:2024wad} and the Jefferson Lab Eta Factory (JEF) \cite{Gan:2020aco}. REDTOP and HIAF anticipate substantially larger pseudoscalar meson yields than we estimate for LDMX, but they primarily study the visible channels. For invisible decays, a study of the proposed Super Tau--Charm Facility (STCF) in China projects 90\% confidence limits of $1.8 \times 10^{-7}$ for the $\eta$ and $4.1 \times 10^{-7}$ for the $\eta'$ \cite{Tao:2026xlz}. Under our assumptions about the recoil veto and backgrounds, LDMX could probe branching fractions of order $10^{-8}$ for both mesons, an improvement of roughly an order of magnitude over the STCF projections.

To compete with these proposed future factories, we need to substantially increase the meson yield. Increasing the EoT substantially beyond the planned exposure would be challenging. A thicker target could increase the meson yield per incident electron, and to determine whether that gain would improve the sensitivity to rare decays, we would need to study how the target material and thickness affect both meson production and the reconstruction of the final state. Even with the planned target, LDMX could use the data collected in its dark matter search to set competitive limits on invisible $\eta$ and $\eta'$ decays. A dedicated trigger would extend this program to visible decays.


\begin{acknowledgments}
The authors thank Daniele Alves, and Gowri Sundersean for collaboration on the initial part of the project. The authors would also like to thank Kevin Zhou, Aidan Reilly, and Alessandro Russo for general discussions and feedback. PS, and SK are supported by the U.S. Department of Energy under contract number DE-AC02-76SF00515. SK would like to acknowledge the use of Cursor, and the AI models therein to help with the implementation of the numerical calculations in the project. Claude was used to edit this draft, but the content presented here is human generated. Lastly, for the computations, we used NumPy \cite{harris2020array}, SciPy \cite{2020SciPy-NMeth}, Matplotlib \cite{Hunter:2007}, and pandas \cite{reback2020pandas, mckinney-proc-scipy-2010}.
\end{acknowledgments}


\appendix

\section{Cross-section Calculation} \label{app:cross_section_calc}
In this appendix we discuss the computation of the coherent, and incoherent contribution to the photoproduction process. We discuss the coherent production \ref{subapp:coh_calc}, the incoherent production \ref{subapp:inc_calc}, and the approximations involved in the calculations \ref{subapp:approx}.

\subsection{Coherent Production}
\label{subapp:coh_calc}
 
We use Glauber form factors to compute the coherent corss-section, following the approach of \cite{Faeldt:1972db}. We follow the conventions of \cite{GevorkyanNote2007, Gevorkyan:2009ge} and used the values therein. The differential cross-section for coherent production is,
\begin{equation}
\label{eq:ff_xsec}
\dv{\sigma_{\rm coh}}{\Omega} = |T_C + e^{i \varphi} T_S|^2,
\end{equation}
where $T_C$, and $T_S$ refer to the Coulomb and Strong production amplitudes respectively, and $\varphi$ is the relative phase of the two terms. The form factors are,
\begin{align}
\label{eq:F_C}
    T_C &= Z \sqrt{8 \alpha \G_{\g \g}} \left( \frac{\beta}{m_{P}} \right)^{3/2} \frac{E_\g^2 \sin \theta}{q^2 + \Delta^2} F_{\rm em} (q, \Delta) \\
\label{eq:F_S}
    T_S &= A q \phi(0) \left( F_A(q, \Delta) - w F_I(q, \Delta) \right)
\end{align}
where $q = E_\g \sin\theta$ and $\Delta = m_{P}^2/(2E_\g)$ are the transverse and longitudinal momentum transfers, and $\beta$ is the meson velocity. For the Coulomb term, $\G_{\g \g} \equiv \G (P \to \g \g)$ is the measured width, and for the strong term, $\phi(0)$ is the forward spin-independent amplitude.
 
The form factors can be found in \cite{GevorkyanNote2007}, but we list them here for completeness.
\begin{align}
\label{eq:ff_em}
    F_{\rm em} &= 2 \pi \frac{q^2+\Delta^2}{q} \int_0^\infty \dd{b} \int_{-\infty}^{\infty} \dd{z}  \frac{b^2}{r^3} J_1(qb) \nonumber \\
    &\quad \times e^{i\Delta z} S(b,z) \int_0^r \dd{x} x^2 \rho(x) \\
    \label{eq:ff:FA}
    F_A &= -\frac{2\pi}{q} \int_0^\infty \dd{b} \int_{-\infty}^{\infty} \dd{z} b J_1(qb) \nonumber \\
    & \quad \times \pdv{\rho (b, z)}{b} e^{i\Delta z} S(b,z) \\
    \label{eq:ff:FI}
    F_I &= - \frac{\pi\sigma'A}{q} \int_0^\infty \dd{b}\iint_{z_1<z_2}\dd{z_1} \dd{z_2} b J_1(qb) \nonumber \\ 
    & \quad \times \rho(b,z_1) \pdv{\rho(b,z_2)}{b} S(b,z_1) \nonumber \\
    & \quad\times e^{i\Delta_\rho (z_1 - z_2)+ i\Delta z_2},
\end{align}
with $r=\sqrt{b^2+z^2}$ and the meson survival amplitude, and 
\begin{align}
\label{eq:abs}
    S(b,z) &= \exp \left( - \frac{\sigma' A}{2} \int_z^\infty  \dd{z'} \rho(b, z') \right), \\
\label{eq:sigma_prime}
    \sigma' &= \sigma_{PN} \left( 1 - i \frac{{\rm Re} f(0)}{{\rm Im} f(0)}\right),
\end{align}
where $\sigma_{PN}$ and $f(0)$ are the total cross section and forward amplitude of $PN$ scattering. $F_{\rm em}$ is the Fourier transform of the transverse Coulomb field of the nucleus, weighted by $S$. $F_A$ is the strong form factor with absorption, and $F_I$ describes photon shadowing. The factor of $w$ in \eqref{eq:F_S} is the shadowing factor, and determines how strong the effect of the re-scattering within the nucleus is.

For nuclear matter, we choose the 3-parameter fermi distribution,
\begin{equation}
\label{rho}
    \rho(r) = \rho_0 \frac{1 + \beta r^2/R^2}{1 + e^{(r - R)/c}}.
\end{equation}
This is the charge density, and $\rho_0$ is chosen such that this distribution normalizes to unity. There is also the mass distribution, which is $A \rho(r)$, which normalizes to the mass number $A$.

\subsection{Incoherent Production} \label{subapp:inc_calc}

We compute the incoherent photoproduction cross-section using the approach of \cite{Paryev:2012sf}. The total incoherent nuclear cross-section is,
\begin{equation}
\label{eq:inc_sigma}
    \s_{\gamma A \rightarrow P X} = I_V [A] \left( \frac{Z}{A} \langle \s_{Pp} \rangle_A + \frac{N}{A} \langle \s_{Pn} \rangle_A \right),
\end{equation}
where, $Z$ is the number of protons, $N$ is the number of neutrons, and $A$ is the mass number. The cross-sections are evaluated at a fixed value of the Mandelstam invariant $W$, and computed using the EtaMAID interface \cite{EtaMAID2018web}. The overall factor of $I_V [A]$ is an effective atomic number,
\begin{align}
\label{eq:inc_IV}
    I_V [A] &= 2 \pi A \int_0^R \dd{r_\perp} r_\perp \int_{- \sqrt{R^2 - r_\perp^2}}^{\sqrt{R^2 - r_\perp^2}} \dd{z} \rho \left( \sqrt{r_\perp^2 + z^2} \right) \nonumber \\
    & \qquad \times \exp \left( - \s_{PN} A \int_z^{\sqrt{R^2 - r_\perp^2}} \dd{x} \rho \left( \sqrt{r_\perp^2 + x^2} \right) \right),
\end{align}
where $\s_{PN}$ is the meson-nucleon total cross-section of the meson $P$, again evaluated at a fixed $W$. The last piece of equation \eqref{eq:inc_sigma}, is the nuclear averaged cross-section, which is 
\begin{equation}
\label{eq:inc_avg}
    \langle \s_{PN} \rangle_A = \int \dd[3]{\vb{k}_t} \dd{E_t} P(\vb{k}_t, E_t) \s_{PN} (W).
\end{equation}
Here $ P(\vb{k}_t, E_t)$ is the spectral function, and this accounts for the motion of the off-shell nucleons in the nucleus, the subscript $t$ refers to the target nucleon, and $W = \sqrt{(E_\g + E_t)^2-(\vec{p}_\g + \vec{p}_t)^2}$ is the Mandelstam invariant.

\subsection{Approximations, and threshold values} \label{subapp:approx}
The properties of the $\eta$, and the $\eta'$ are not well measured over the energy ranges that are relevant to this calculation. Given this fact, we make conservative choices for the parameters wherever possible. We start by discussion the approximations common to both \ref{subsubapp:common}, and then separately for the coherent \ref{subsubapp:coh} and incoherent \ref{subsubapp:inc} production.

\subsubsection{Common to both} \label{subsubapp:common}
For the nuclear absorption cross-sections, we use $\s_{\eta N} = 20$ mb \cite{Abrahamian:1973uv}, which is the cross-section at the highest available energy, and, $\s_{\eta' N} = 11.5$ mb \cite{Paryev:2012sf}. The 3pF nuclear density parameters are taken from \cite{DEVRIES1987495}. 

\subsubsection{Coherent production} \label{subsubapp:coh}
The electromagnetic form factor \eqref{eq:F_C}, requires the meson decay widths, which are are $\G (\eta \to \g \g) = 0.516$ keV and $\G (\eta' \to \g \g) = 4.34$ keV \cite{PDG2024}. The shadowing factor in the strong form factor, \eqref{eq:F_S}, $w \sim 0.25$ from pion data. Since this data is not available for $\eta$, and $\eta'$, in order to be conservative, we set $w = 1$ for maximal shadowing. For the the absorption integral, \eqref{eq:sigma_prime}, we need the ratio of the real to imaginary part of the forward scattering cross-section. In \cite{PrimExNote46}, it was noted that setting that factor to $0$ had a negligible effect on the form factors for pions. Following this, we also set it to be $0$. The Coulomb phase has been measured to be around $1$ radian for the pion, but is unmeasured for $\eta$, and $\eta'$. In order to be conservative, we choose a phase of $\pi$ rad, which corresponds to maximal interference. Lastly, the there is no data for the forward scattering amplitude $\phi(0)$, but it is possible to estimate it using the approach of \cite{PrimExNote85}. The value has real variation with CoM energy, and we find that a $\phi(0) \sim 0.1$ GeV$^{-2}$ is a good benchmark for both $\eta$, and $\eta'$ photoproduction.

\subsubsection{Incoherent production} \label{subsubapp:inc}
The off-shell kinematics, and the spectral function, \eqref{eq:inc_avg}, that we use differs from that of \cite{Paryev:2012sf}. We use the Harmonic Oscillator spectral function assuming only the 1S-shell \cite{PhysRevC.50.350},
\begin{equation}
    P(k_i, E) = \left( \frac{b}{\sqrt{\pi}} \right)^3 \exp \left( - \left( b k_i \right)^2 \right) \del \left( E - E_S \right).
\end{equation}
The parameters are calculated using empirical relations in \cite{BLOMQVIST1968545},
\begin{equation}
     b^2 = 0.9 A^{1/3} + 0.7 \text{ fm}^2.
\end{equation}
The energies for the 1s shell for the relevant elements are $E_C = 40$ MeV \cite{Lapikas:1999ss}, $E_O = 40$ MeV \cite{JeffersonLabHallA:2000kkw}, $E_{Si} = 50 $ MeV \cite{Miklukho:2014jla}, and $E_{Pb} = 47 $ MeV \cite{Anders:2015dpa}, where the subscript denotes the element. We note that there is no data available for Tungsten, so we use the available data for Lead instead. We estimate that the effect of ignoring the other shells introduces an error at worst of $10\% $, and this is acceptable for the order of magnitude estimate. For the invisible case, this error is subdominant to the errors introduced from the approximations made in calculating $\epsilon_{\rm veto}$. This is further emphasized the dependance of $\epsilon_{\rm veto}$ on the choice of cut-off, as is evident from figure \ref{fig:veto}, and table \ref{tab:veto_vals}. For the visible case, the approximation of a flat Dalitz phase space distribution, and simplifying assumptions about backgrounds, contribute at this level, so this is acceptable for an order of magnitude projection.

\section{Estimating the Veto} \label{app:veto_calc}

\begin{figure*}[t]
\centering
\includegraphics[width=0.8\textwidth]{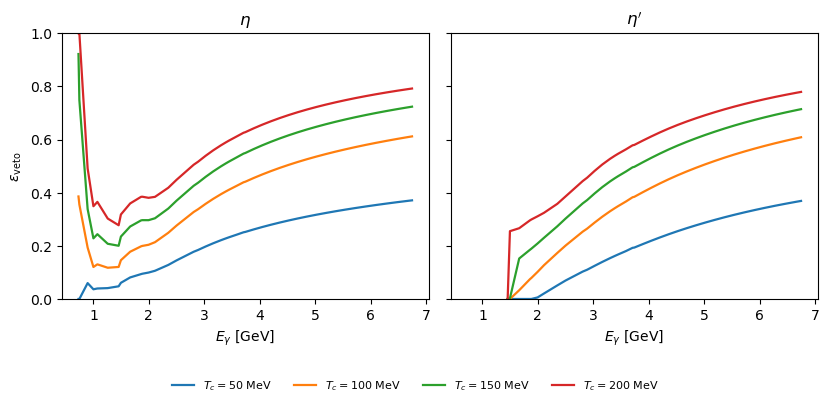}
\caption{This is a plot of the fraction of events, $\epsilon_{\rm veto}$, for the incoherently produced mesons for which the nucleon $T_N$, has recoil energy is less than a cut off $T_v$, as a function of the photon energy $E_\g$, evaluated for for $T_v = 50, 100, 150,$ and $200$ MeV. The plots presented here are for nuclei with $N = Z$, which holds for the most abundant isotopes of the of the calorimeter materials, $^{12}$C, $^{16}$O, $^{28}$Si. These curves change marginally for small differences in proton and neutron content. The values of $\epsilon_{\rm veto}$ that matter at each run are listed in table \ref{tab:veto_vals}, but we note that near these values, the slope is very weak. For the realistic scenario at the detector where a range of photon energies are relevant, the value of $\epsilon_{\rm veto}$ that we use is a good representative value.}
\label{fig:veto}
\end{figure*}

The ejected nucleons must have sufficiently small energies to not trigger the vetoes, therefore we only keep those events for which the recoil nucleon has energy lower than a veto threshold $T_v$. We can translate the kinetic energy cut to an angular cut,
\begin{equation}
    \cos\theta_v = \frac{W (E_\g - T_v) - E_M^* (E_\g + m_N)}{E_\g q},
\end{equation}
where $E_M^*$, and $q$ are the energy and momentum of the meson in the CoM frame, and the reader is referred to chapter 49 of the PDG, \cite{ParticleDataGroup:2026mpi}, for more details. The kinematic invariant $W = \sqrt{s}$, is chosen to be $W = \sqrt{m_N^2 + 2 m_N E_\g}$, which follows from the rest frame kinematics. Using this angular cut, we define the fraction of events that survive the cut as,
\begin{equation}
    f_{p/n} = \frac{\int_{\cos\theta_c}^{1} \dd{\cos \theta} (\text{d}\s_{p/n} / \text{d}\Omega) }{\int_{-1}^{1} \dd{\cos \theta} (\text{d}\s_{p/n} / \text{d}\Omega)},
\end{equation}
where the $p/n$ refers to proton/neutron. For a nucleus with $N$ neutrons, and $Z$ protons, we define the veto factor as a weighted average, 
\begin{equation}
    \epsilon_{\rm veto} = \frac{Z \s_p f_p + N \s_n f_n}{Z \s_p + N \s_n},
\end{equation}
where the cross-section $\s_{p/n}$ is picked at a fixed $W$. The content of the nuclei, $Z$ and $N$, dictate the shape of the veto curve.

We have ignored the random motion of the bound off-shell nucleons in the nucleus. We estimate that including this effect changes the result from the free fermion calculation at only the percent level, and for the order of magnitude projection that we aim for, this is an acceptable approximation. We choose the $T_v = 50$ MeV for conservative bounds, and $T_v = 200$ MeV for optimistic bounds. The data for a range of intermediate cut-offs is recorded in table \ref{tab:veto_vals}, and is plotted in figure \ref{fig:veto} for the relevant energy range.

\begin{table}[h]
\centering
\renewcommand{\arraystretch}{1.5}
\setlength{\tabcolsep}{10pt}
\begin{tabular}{|| c || c | c | c | c | c ||}
\hline
\multirow{2}{*}{Run}
& \multirow{2}{*}{Meson}
& \multicolumn{4}{c||}{$\epsilon_{\rm veto}$, $T_v$ listed below in MeV} \\
\cline{3-6}
& & $50$ & $100$ & $150$ & $200$ \\
\hline\hline
\multirow{2}{*}{I}
& $\eta$  & $0.2$ &  $0.4$ &  $0.5$ & $0.6$ \\
\cline{2-6}
& $\eta'$ & $0.2$ &  $0.3$ &  $0.5$ & $0.5$ \\
\hline
\multirow{2}{*}{II}
& $\eta$  & $0.4$ &  $0.6$ &  $0.7$ & $0.8$ \\
\cline{2-6}
& $\eta'$ & $0.4$ &  $0.6$ &  $0.7$ & $0.8$ \\
\hline
\end{tabular}
\caption{Here we list the the values of $\epsilon_{\rm veto}$ for different cut-offs. In Run I (II) the photon energy is 3.38 (6.75) GeV. Note that $\epsilon_{\rm veto}$ changes by $30 \% - 40 \%$ between the extreme cut-offs, making it the dominant uncertainty in the calculation.}
\label{tab:veto_vals}
\end{table}

\section{Forward Acceptance} \label{app:acceptance_calc}

\begin{figure*}[t]
\centering
\includegraphics[width=0.95\textwidth]{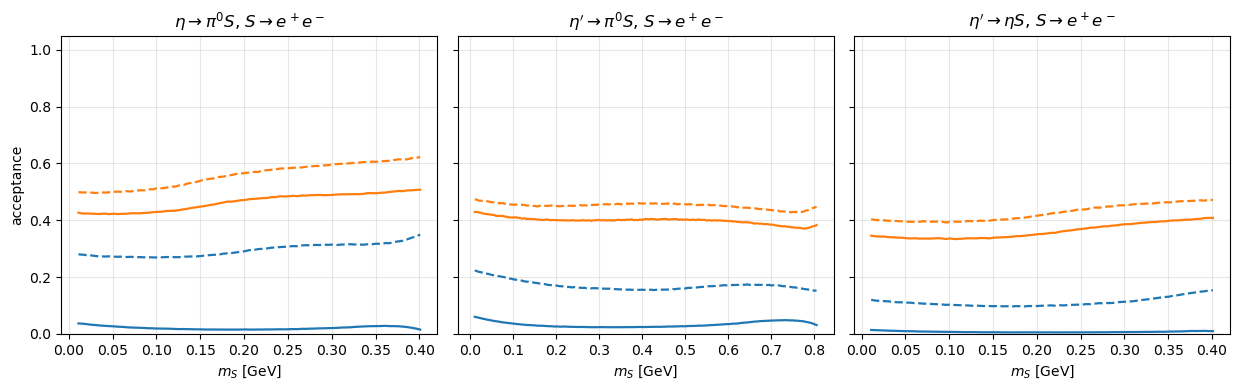}
\includegraphics[width=0.95\textwidth]{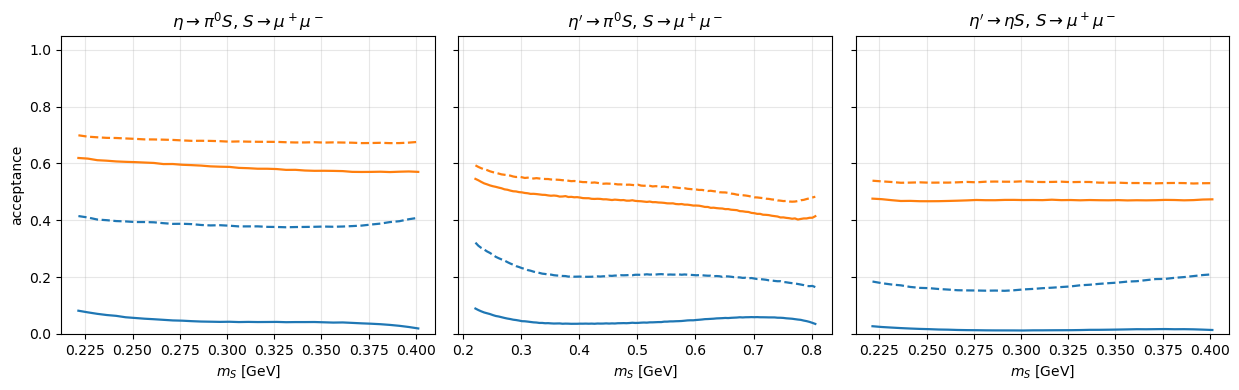}
\includegraphics[width=0.95\textwidth]{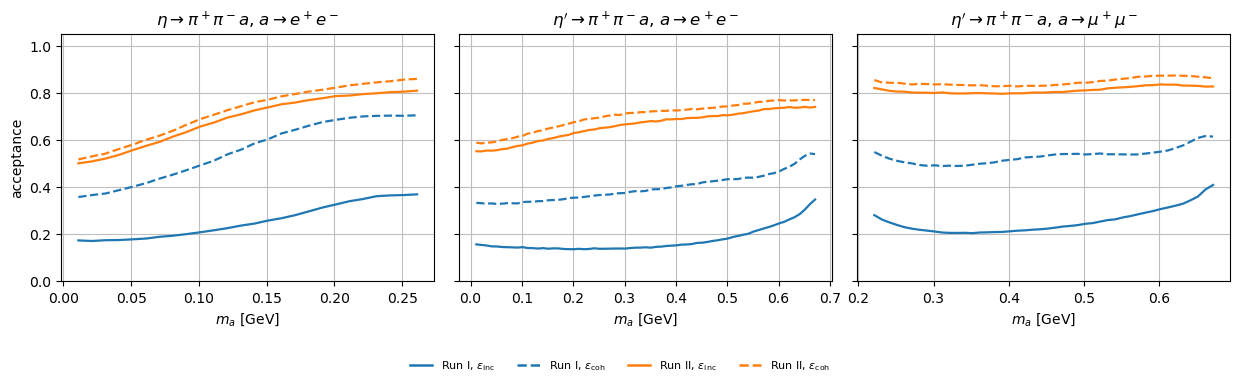}
\caption{Fraction of events $\epsilon_{\rm coh/inc}$ for coherent/incoherent production that survive the cuts in the detector. The top two panels are for decays to scalar $S$, and the bottom panel is for decays to axion $a$. In the top two panels, when considering the scaler mediated processes, we can see that the acceptances have lesser features for the orange Run II values, as opposed to the blue Run I values. The dominant reason for this is, quite simple that fact the all the decay particles are more boosted in Run II resulting in them being less sensitive to the momentum cuts. In all the three panels, we can see that in Run I, $\epsilon_{\rm inc}$ is significantly lower the $\epsilon_{\rm coh}$, and the coherent production becomes relevant, for which the production is collimated.}
\label{fig:vis_acc}
\end{figure*}

We start by discussing the fixed kinematics of the parent meson \ref{subapp:kinematics}, then generation of decay events for two-body and three-body decays \ref{subapp:generating_kinematics}, and end with the computing the acceptances \ref{subapp:acceptance}. 

\subsection{Pseudoscalar Kinematics}  \label{subapp:kinematics}

Here, we explain the fixed photoproduction kinematics for the pseudoscalars produced coherently and incoherently.

\paragraph{Coherent Kinematics:} 
Coherent production is characterized by small transfer momentum, which results in the parent 4-momentum carrying almost all the beam energy in the forward direction and at very small angles. We assume that the parent is aligned with the beam axis, and carries all the photon energy. This is a valid assumption, since the typical range of momentum transfer for coherent production is $m_{P}^2/2E_\g$, which for Run I value is $\sim 81$ MeV, and $\sim 53$ MeV for Run II, both of which are smaller than $4$, and $8$ GeV beam energy values.

\paragraph{Incoherent Kinematics:} 
The lab energy and production angle of each meson are estimated from the EtaMAID photoproduction angular distribution at a fixed $W$. Given the EtaMAID differential cross-sections, we choose the median angle. This angle is boosted to the nucleon rest frame, which is the lab frame. The final lab frame angle is the weighted average of the nucleon lab frame angles for the protons, and neutrons.

\begin{table}[h]
\centering
\renewcommand{\arraystretch}{1.5}
\setlength{\tabcolsep}{7pt}
\begin{tabular}{||c||c|c|c|c||}
\hline
Run & Meson & $E_\gamma$ (GeV)
& $\theta_{\rm lab}$ ($^\circ$) & $E_{\rm lab}$ (GeV) \\
\hline
\multirow{2}{*}{I}
& $\eta$  & $1.9$ & $23.7$ & $1.6$ \\
\cline{2-5}
& $\eta'$ & $2.5$ & $15.7$ & $2.2$ \\
\hline
\multirow{2}{*}{II}
& $\eta$  & $2.8$ & $11.4$ & $2.7$ \\
\cline{2-5}
& $\eta'$ & $3.7$ & $7.4$ & $3.6$ \\
\hline
\end{tabular}
\caption{Photon energies and the corresponding meson lab-frame angles and energies for Run I and Run II. The incoherent acceptance is computed using $\theta_{\rm lab}$ and energy $E_{\rm lab}$, and coherent acceptance is computed using the beam energy $E_\g$ and is aligned with the beam axis. These values are computed for Tungsten with $Z = 74$, $N = 110$.}
\label{tab:meson_kinematics}
\end{table}

\subsection{Generating Kinematics} \label{subapp:generating_kinematics}
Here we discuss the generation of events for two, and three body decays.

\paragraph{Two-body Decays:} \label{para:2_body} 
The rest frame kinematics is fixed by momentum conservation. The angles are chosen by random sampling. The cosine of the polar angle bis uniformly distributed between $[-1,1]$, and the azimuthal angle is uniformly distributed between $[0, 2\pi)$. 

\paragraph{Three-body Decays:} \label{para:3_body} 
The decay events are generated by a random sampling a flat distribution of events in the Dalitz phase space for 3-body decays, in the parent rest frame. These invariants fix the energies of the decay particles, and the remaining angular dependence for the 3-momenta are re-construct by an isotropic sampling of Euler angles, assuming an unpolarized parent. Two of the angles are uniformly distributed in $[0, 2\pi)$, and the cosine of the other angle is uniformly distributed in $[-1,1]$. We note that distribution of events in the Dalitz phase space is ultimately a model dependent question, and is not expected to affect the order of magnitude of the acceptance. \\

The generated events in both cases are in the parent rest frame. In the lab frame, the parent has an energy and polar angle as tabulated in \ref{tab:meson_kinematics}. A boost to the lab frame corresponds to the boost matrix that gives the rest frame parent the 4-momentum that it had in the lab frame. Boosting the decay products to the lab frame corresponds to acting on all the decay products for a specific event by the appropriate boost matrix.

\subsection{Process Dependent Acceptances} \label{subapp:acceptance}
Here, we discuss how the kinematics is used to calculate the acceptance factors for each of the decay channels. 

\paragraph{Decays to Scalar:} The processes that can give rise to a scalar are $\eta/\eta' \to \pi^0 S $, and $\eta' \to \eta S$, followed by $\pi^0/\eta \to \g \g$. For each of these instances, we employ the two-body procedure discussed in \ref{para:2_body}.

\paragraph{Decays to Axion:} The processes that can give rise to an axion are $\eta/\eta' \to \pppm a $, following which $a \to \lplm$. The 3-body parent decay events are generated following \ref{para:3_body}, and then the axion decay is generated following \ref{para:2_body}. \\

Once these decay events have been generated for each BSM particle mass, we impose the angular and momentum cuts as discussed in section \ref{subsec:acceptance}, and this gives us the acceptance factors. They are plotted as a function of the mass of the BSM particle in figure \ref{fig:vis_acc}. 

\nocite{*}

\bibliography{ref}

\end{document}